\documentclass[11pt,a4paper,reqno,oneside]{amsart}
\usepackage[T1]{fontenc}
\usepackage[utf8]{inputenc}
\usepackage{lmodern}
\usepackage{amssymb}
\usepackage{xcolor}
\usepackage{enumitem}
\usepackage{microtype}
\usepackage{hyperref}
\usepackage{geometry}
\usepackage{orcidlink}
\usepackage[foot]{amsaddr}
\newcommand\blfootnote[1]{%
  \begingroup
  \renewcommand\thefootnote{}\footnote{#1}%
  \addtocounter{footnote}{-1}%
  \endgroup
}

\setlist[enumerate,1]{label=(\alph*),leftmargin=*,itemsep=2pt,topsep=4pt}
\setlist[enumerate,2]{label=(\roman*),ref=(\roman*),leftmargin=*,itemsep=2pt,topsep=2pt}
\setlist[itemize]{leftmargin=*,itemsep=2pt,topsep=4pt}
\allowdisplaybreaks

\usepackage[
  backend=bibtex,
  style=numeric-comp,
  sorting=nyt,
  giveninits=true,
  maxbibnames=8,
  natbib=true,
  doi=false,
  isbn=false,
  url=false,
  eprint=false
]{biblatex}
\renewbibmacro{in:}{}
\renewbibmacro*{addendum+pubstate}{}
\AtEveryBibitem{%
  \clearfield{day}\clearfield{month}\clearfield{number}%
  \clearfield{pagetotal}\clearfield{volumes}\clearfield{language}%
  \clearfield{issn}\clearfield{isbn}}
\DeclareFieldFormat{journaltitle}{#1\isdot}
\DeclareFieldFormat[article,periodical]{volume}{\mkbibbold{#1}}
\DeclareFieldFormat{pages}{#1}
\DeclareFieldFormat{edition}{\ifinteger{#1}{\mkbibordedition{#1}}{#1}~\bibstring{edition}}
\newbibmacro{string+doiurleprint}[1]{%
  \iffieldundef{doi}{%
    \iffieldundef{url}{%
      \iffieldundef{eprint}{#1}%
      {\href{https://arxiv.org/abs/\thefield{eprint}}{#1}}}%
    {\href{\thefield{url}}{#1}}}%
  {\href{https://doi.org/\thefield{doi}}{#1}}}
\DeclareFieldFormat{title}{\usebibmacro{string+doiurleprint}{\mkbibemph{#1}}}
\DeclareFieldFormat[article,periodical,inbook,incollection,inproceedings,thesis,report,misc,online]{title}%
  {\usebibmacro{string+doiurleprint}{``#1''\isdot}}

\newtheorem{theorem}{Theorem}
\newtheorem{proposition}{Proposition}
\newtheorem{lemma}{Lemma}
\newtheorem{corollary}{Corollary}
\theoremstyle{definition}
\newtheorem{definition}{Definition}
\newtheorem{remark}{Remark}

\newcommand{\ii}{\mathrm{i}}
\newcommand{\ee}{\mathrm{e}}
\newcommand{\dd}{\mathrm{d}}
\newcommand{\C}{\mathbb{C}}
\newcommand{\R}{\mathbb{R}}
\newcommand{\Z}{\mathbb{Z}}
\newcommand{\N}{\mathbb{N}}
\newcommand{\hil}{\mathcal{H}}
\newcommand{\U}{\mathcal{U}}
\newcommand{\dom}{\mathcal{D}}
\newcommand{\braket}[2]{\langle #1,#2\rangle}
\newcommand{\proj}[1]{|#1\rangle\langle #1|}
\newcommand{\ketbra}[2]{|#1\rangle\langle #2|}
\newcommand{\norm}[1]{\lVert #1\rVert}
\DeclareMathOperator{\spn}{span}
\DeclareMathOperator{\supp}{supp}
\DeclareMathOperator{\ran}{ran}

\definecolor{cblue}{rgb}{0.16, 0.32, 0.75}
\definecolor{cred}{rgb}{0.7, 0.11, 0.11}
\hypersetup{colorlinks=true,linkcolor=cred,citecolor=cblue,urlcolor=black}

\title[Rank-one quantum control in infinite dimensions and closed waveguides]{Rank-one quantum control in infinite dimensions \\with application to closed waveguides}
\hypersetup{pdftitle={Rank-one quantum control in infinite dimensions with application to closed waveguides},pdfauthor={Davide Lonigro}}

\author{Davide Lonigro\textsuperscript{\,1,$\star$}\hspace{2pt}\orcidlink{0000-0002-0792-8122}}
\address{\textsuperscript{1}Department of Physics, Friedrich-Alexander-Universit\"at Erlangen-N\"urnberg, Staudtstra{\ss}e 7, 91058 Erlangen, Germany}

\renewcommand*{\thefootnote}{\fnsymbol{footnote}}

\begin{document}
\begin{abstract}
Approximate controllability of infinite-dimensional quantum systems is usually established through conditions on the spectral gaps of the drift, which are hard to verify if the spectrum is not known explicitly. We show that no such condition is needed if the drift has compact resolvent and the controls are rank-one projections: approximate controllability is then equivalent to two conditions relating the controls to the eigenvectors of the drift, which are the same whether one steers a single state or finitely many states simultaneously. Moreover, a single control is sufficient for almost every choice of the static amplitudes of the others. We apply these results to quantum emitters with tunable frequencies in a closed waveguide, in the one-excitation sector. While the energy levels are in general only known implicitly, controllability can be decided exactly: it holds if and only if the distances between the emitters are not all commensurate with the length of the waveguide. However, it is impossible in arbitrarily small time, and is lost in an infinite waveguide.
\end{abstract}

\maketitle
\thispagestyle{empty}

\footnotetext{\textsuperscript{$\star$}Correspondence: \href{mailto:davide.lonigro@fau.de}{\texttt{davide.lonigro@fau.de}}.}

\vspace{-0.5cm}
\noindent%

\section{Introduction}

In finite dimension, the controllability of a quantum system can be decided by an algebraic
criterion, the Lie algebra rank condition~\cite{DAlessandro2021}. This does not simply carry
over to infinite dimension. Even if the control operators are bounded, the Schr\"odinger equation
is never exactly controllable on the whole unit sphere of an infinite-dimensional Hilbert
space~\cite{Ball1982}, and one has to consider approximate controllability.
Here this is understood in a strong sense, also called approximate simultaneous
controllability~\cite{Boscain2012} or strong operator controllability~\cite{Keyl2019}: finitely many
orthonormal states can be steered at once, with the same controls, arbitrarily close to any other
such family. If the drift has discrete spectrum, well-known sufficient criteria for approximate
controllability are given in~\cite{Chambrion2009,Boscain2012,Boscain2014}. In~\cite{Balmaseda2025} they were extended to
systems in which only the form domain of the Hamiltonian, and not its operator domain, is
independent of the controls; this includes singular perturbations, such as point interactions.
All these criteria are based on resonant control: a transition is induced by tuning the control
to the corresponding spectral gap, provided that this does not induce other transitions as well.
They thus require conditions on the gaps of the drift, typically the absence of resonances. Such
conditions hold generically~\cite{MasonSigalotti2010}, and can often be achieved by perturbing
the drift; still, they must be addressed for each model, which can be difficult if its spectrum
is not known explicitly.

Quantum emitters in a waveguide provide a natural example. They are among the main platforms of
quantum optics, with applications to quantum technologies~\cite{Sheremet2023}; in some
realisations, such as superconducting circuits, the frequencies of the emitters can be tuned in
time~\cite{Blais2021}, and it is natural to use them as controls. In a \emph{closed} waveguide,
i.e.\ a ring of finite length~\cite{Lonigro2021ring,Ammara2025}, the spectrum is discrete, and
one obtains a control system within the scope of the criteria above. However, the eigenvalues are in general only known implicitly, as solutions of a transcendental
equation, and so are the gaps. To our
knowledge, the rigorous controllability results on spin--boson models concern finitely many modes
of the field: the Rabi model~\cite{Boscain2015}, the Jaynes--Cummings
model~\cite{PinnaPanati2018}, and its generalisations to several atoms~\cite{Keyl2014} and several
cavities~\cite{HeinzeKeyl2018}. In particular, the results in~\cite{Boscain2015,PinnaPanati2018}
are obtained by proving that the spectrum is non-resonant for almost every value of the coupling.

\subsection{Main results and outline of the paper}
In this paper we take into account all the infinitely many longitudinal modes of the waveguide, and we follow a different route, which does not require any knowledge of the
spectral gaps. We restrict ourselves to the sector with one excitation, which is preserved by the evolution in the
rotating-wave approximation. Here the system is described by a Friedrichs--Lee
model~\cite{Friedrichs1948,Lee1954,Facchi2021,Lonigro2022selfenergy}. In the one-excitation sector, changing the frequency of an emitter is a
\emph{rank-one} control. This property and the discreteness of the spectrum are all we need, and they are not specific to this model.

We thus first
study the problem in an abstract framework in Section~\ref{sec:rankone}. We consider an arbitrary drift with compact resolvent and finitely many
rank-one controls, and show that approximate controllability is equivalent to two conditions on
the overlaps between the controls and the eigenspaces of the drift
(Theorem~\ref{thm:criterion}). This is a characterisation: the conditions are necessary as well as sufficient, they do not involve the spectral
gaps, and they allow for degenerate eigenvalues, with multiplicity up to the number of controls.
They also imply that, for these systems, steering single states, density matrices, or finitely
many states at once is equivalent. Moreover, if they hold, a single control is sufficient for
almost every choice of the static amplitudes of the others (Proposition~\ref{prop:onecontrol}).
In finite dimension, related results were obtained for graphs~\cite{Godsil2010} and spin
networks~\cite{Wang2012}; in infinite dimension, we rely on the recurrence of the free
evolution, as in~\cite{Bliss2014,Keyl2019}, but without assuming, as in~\cite{Keyl2019}, that
the eigenvalues are simple and rationally independent. The price to pay, besides the restriction
to rank-one controls, is that approximate controllability in arbitrarily small time is always
excluded: the states orthogonal to all the controls obey a speed limit which does not depend on
the strength of the latter (Proposition~\ref{prop:time}).

In Section~\ref{sec:ring} we apply these results to the closed waveguide. We prove that $N$ emitters give approximate
controllability if and only if their distances are not all commensurate with the length of the
waveguide, in which case, generically, it is sufficient to vary the frequency of one of them
(Theorem~\ref{thm:ring}). This is an exact criterion, which only involves the positions of the
emitters: it does not depend on their static frequencies, on the coupling, or on the dispersion
relation of the photons. The spectral gaps, instead, depend on all of them, and are not known explicitly in general; controllability can still be decided, because the controls have rank one.

Finally, in Section~\ref{sec:limitations} we discuss two limitations: the time needed to control some states grows without bound as the distances approach commensurate
values, and approximate controllability is lost in an infinite waveguide,
where photons can escape (Proposition~\ref{prop:open}). Final considerations are collected in Section~\ref{sec:conclusions}.

\section{Rank-one controls}\label{sec:rankone}

\subsection{Setting and controllability criterion}\label{sec:criterion}

Let $\hil$ be a separable complex Hilbert space, with scalar product antilinear in the first argument, and let $\U(\hil)$ be its unitary group. Let $H$ be a self-adjoint operator on $\hil$ with compact resolvent, and let $e_1,\dots,e_M\in\hil$ be unit vectors. We consider the control system
\begin{equation}\label{eq:system}
 \ii\frac{\dd}{\dd t}\psi(t)=\Big(H+\sum_{j=1}^Mu_j(t)\proj{e_j}\Big)\psi(t),
\end{equation}
with $u_1,\dots,u_M\in L^1_{\mathrm{loc}}([0,\infty);\R)$. Here and in the rest of the paper we fix the initial time to zero. As the controls enter through
bounded operators, \eqref{eq:system} has a unique unitary propagator, which we denote by $U(t)$,
$t\geq0$. In general, $\psi(t)=U(t)\psi(0)$ solves~\eqref{eq:system} in the weak sense, that is,
after taking the scalar product with any vector in the domain of $H$, for almost every $t$; if $\psi(0)$ is in the domain of $H$ and the controls are piecewise $C^1$, it is a strong solution
between any two consecutive jumps of the controls.

Given $u_0\in\R\setminus\{0\}$, let $\U_{u_0}$ be the set of all finite products of the operators
\begin{equation}
 \ee^{-\ii tH},\quad \ee^{-\ii t(H+u_0\proj{e_j})},\qquad t\geq0,\ j=1,\dots,M,
\end{equation}
that is, of all propagators obtained by switching on at most one control at a time, with constant amplitude $u_0$.

\begin{definition}\label{def:controllability}
The system~\eqref{eq:system} is \emph{approximately controllable} if the set of its
propagators $U(T)$, for all $T\geq0$ and all controls
$u_1,\dots,u_M\in L^1_{\mathrm{loc}}([0,\infty);\R)$, is dense in $\U(\hil)$ with respect
to the strong operator topology.
\end{definition}

\begin{remark}\label{rem:simultaneous}
Approximate controllability in the sense of Definition~\ref{def:controllability} is equivalent to approximate simultaneous controllability of
finitely many orthonormal states. More generally, a set $\mathcal{G}\subset\U(\hil)$ is
strongly dense in $\U(\hil)$ if and only if, for any two finite orthonormal families
$\phi_1,\dots,\phi_n$ and $\chi_1,\dots,\chi_n$ in $\hil$ and any $\delta>0$, there is
$Z\in\mathcal{G}$ such that
\begin{equation}
 \norm{Z\phi_i-\chi_i}\leq\delta\qquad\text{for all }i=1,\dots,n .
\end{equation}
Indeed, by definition of the strong topology, $\mathcal{G}$ is dense if and only if, for all
$W\in\U(\hil)$, $\psi_1,\dots,\psi_m\in\hil$ and $\epsilon>0$, there is $Z\in\mathcal{G}$
such that $\norm{Z\psi_k-W\psi_k}\leq\epsilon$ for all $k$. By expanding the $\psi_k$ in an
orthonormal basis of their linear span, we see that it is sufficient to consider orthonormal
families $\phi_1,\dots,\phi_n$. Finally, the vectors $\chi_i=W\phi_i$ form an orthonormal
family, and every orthonormal family with $n$ elements is of this form for some
$W\in\U(\hil)$.

In particular, taking $n=1$, if~\eqref{eq:system} is approximately controllable, then every
state can be steered arbitrarily close to any other state with the same norm. The converse is
not true in general, as the notion considered here requires the same controls to steer several
states at once; for the system~\eqref{eq:system}, however, the two notions turn out to be
equivalent, see Theorem~\ref{thm:criterion}. The notion considered here is called \emph{approximate simultaneous controllability}
in~\cite{Boscain2012}, and \emph{strong operator controllability}
in~\cite{Keyl2019,HeinzeKeyl2018}.
\end{remark}

We now present a general controllability result for the system~\eqref{eq:system}: approximate
controllability is \emph{equivalent} to two conditions on $H$ and $e_1,\dots,e_M$,
\ref{cond:i} and~\ref{cond:ii} below. Heuristically, \ref{cond:i} means that no state remains
invisible to all the controls under the evolution generated by the drift, for which it is
sufficient to consider the eigenvectors of $H$; \ref{cond:ii} means that the controls cannot be
divided into two groups which act on decoupled subspaces, that is, on mutually orthogonal
subspaces which are invariant under the drift.

\begin{theorem}\label{thm:criterion}
The following statements are equivalent:
\begin{enumerate}
 \item the system~\eqref{eq:system} is approximately controllable;
 \item for every $u_0\in\R\setminus\{0\}$, the set $\U_{u_0}$ is strongly dense in $\U(\hil)$;
 \item the following two conditions hold:
 \begin{enumerate}
  \item\label{cond:i} no eigenvector of $H$ is orthogonal to all of $e_1,\dots,e_M$;
  \item\label{cond:ii} there is no partition of $\{1,\dots,M\}$ into two nonempty sets $I,I'$ such that, for all $j\in I$, $j'\in I'$ and $t\in\R$, we have $\braket{e_j}{\ee^{-\ii tH}e_{j'}}=0$;
 \end{enumerate}
 \item for all normalised $\psi,\chi\in\hil$ and all $\delta>0$, there are $T\geq0$ and
 controls such that $\norm{U(T)\psi-\chi}\leq\delta$.
\end{enumerate}
\end{theorem}

The proof of Theorem~\ref{thm:criterion} is given in Section~\ref{sec:proof}. Here we
discuss some of its consequences. First of all, approximate controllability does not depend on
the class of controls: by the equivalence between (a) and (b), Definition~\ref{def:controllability} is unchanged if
$L^1_{\mathrm{loc}}([0,\infty);\R)$ is replaced by any smaller class containing the
piecewise constant functions with values in $\{0,u_0\}$, for some $u_0\neq0$. Moreover, approximate controllability is also equivalent to controllability in the sense of
density matrices, i.e.\ to the property that, for any two unitarily equivalent density matrices
$\rho_0,\rho_1$ and any $\delta>0$, there are $T\geq0$ and controls such that
$\norm{U(T)\rho_0U(T)^*-\rho_1}_1\leq\delta$, where $\norm{\cdot}_1$ is the trace norm. The former
always implies the latter, cf.~\cite{Boscain2012}. Conversely, by choosing $\rho_0$ and $\rho_1$ of
rank one, we obtain (d) up to a phase, which is sufficient to prove (c), see
Section~\ref{sec:proof}.

Finally, the compactness of the resolvent of $H$ is only used in the proof through the fact that $H$
has an orthonormal basis of eigenvectors. Theorem~\ref{thm:criterion} thus holds, with the same
proof, for all self-adjoint operators $H$ with this property, and so does
Corollary~\ref{cor:cyclic} below.

Consider now the case of a single control, $M=1$. Condition~\ref{cond:ii} is then void, while
condition~\ref{cond:i} states that no eigenvector of $H$ is orthogonal to $e_1$. This is equivalent to
$e_1$ being \emph{cyclic} for $H$, i.e.\ to the linear span of
$\{\ee^{-\ii tH}e_1:t\in\R\}$ being dense in $\hil$. Indeed, an eigenvector of $H$ orthogonal
to $e_1$ is also orthogonal to $\ee^{-\ii tH}e_1$ for all $t\in\R$. Conversely, the orthogonal
complement of all these vectors is invariant under $\ee^{-\ii tH}$ and, if it is not trivial,
it contains an eigenvector of $H$, since $H$ has compact resolvent. Moreover, if~\ref{cond:i} holds,
all the eigenvalues of $H$ are simple, as every eigenspace of dimension at least two contains
a nonzero vector orthogonal to $e_1$. We have thus obtained the following result.

\begin{corollary}\label{cor:cyclic}
Let $M=1$. The system~\eqref{eq:system} is approximately controllable if and only if $e_1$ is
cyclic for $H$. In this case, all the eigenvalues of $H$ are simple.
\end{corollary}

\begin{remark}\label{rem:spectral}
Conditions~\ref{cond:i} and~\ref{cond:ii} can be verified on the eigenspaces of $H$. We will not need
this in the proofs, but it clarifies which properties of the drift are involved, and makes the
comparison with the criteria based on spectral gaps easier. Let $P_\lambda$ be the orthogonal
projection onto $\ker(H-\lambda)$. As $\braket{e_j}{\phi}=\braket{P_\lambda e_j}{\phi}$ for all
$\phi\in\ker(H-\lambda)$, \ref{cond:i} holds if and only if, for every eigenvalue $\lambda$ of $H$,
the vectors $P_\lambda e_1,\dots,P_\lambda e_M$ span $\ker(H-\lambda)$. In particular, the
multiplicity of each eigenvalue is at most $M$. Moreover, we have
\begin{equation}
 \braket{e_j}{\ee^{-\ii tH}e_{j'}}=\sum_\lambda\ee^{-\ii t\lambda}\braket{e_j}{P_\lambda e_{j'}},
\end{equation}
where the series converges absolutely, and vanishes for all $t\in\R$ if and only if all its
coefficients do. Hence~\ref{cond:ii} holds if and only if there is no partition of $\{1,\dots,M\}$
into two nonempty sets $I,I'$ such that $\braket{e_j}{P_\lambda e_{j'}}=0$ for all $j\in I$,
$j'\in I'$ and all eigenvalues $\lambda$. Both conditions thus depend on the eigenspaces of $H$, but
not on the values of its eigenvalues.

If all the eigenvalues of $H$ are simple, with normalised eigenvectors $(\phi_k)_{k\geq1}$,
then~\ref{cond:i} and~\ref{cond:ii} hold if and only if the graph with vertices
$\{\phi_k\}_{k\geq1}\cup\{e_1,\dots,e_M\}$, in which $\phi_k$ and $e_j$ are adjacent whenever
$\braket{\phi_k}{e_j}\neq0$, is connected. This is analogous to the connectedness chains
of~\cite{Boscain2012}, but here no condition is imposed on the gaps.
\end{remark}

Let us compare these results with the criteria based on spectral gaps. Apart from the compactness
of the resolvent, we make no assumption on the eigenvalues of $H$, and in particular we allow for
resonances. For instance, let $\hil$ be infinite-dimensional, let $M=1$, let $e_1$ be cyclic, and let
the eigenvalues of $H$ be equally spaced. Then~\eqref{eq:system} is approximately controllable by
Corollary~\ref{cor:cyclic}. However, every spectral gap occurs infinitely many times, and all the
corresponding transitions are induced by the control, as $e_1$ is not orthogonal to any
eigenvector: the criterion of~\cite{Boscain2012} does not apply. The one of~\cite{Boscain2014}, which covers
several controls and allows for some resonances, does not apply either, as it requires that
finitely many levels can be controlled without exciting the others. In such cases, one can
replace $H$ with $H+c\proj{e_1}$, which amounts to shifting the control by a constant, and try to show by
analytic perturbation theory that the resonances disappear for almost every $c\in\R$; a similar
strategy is used in~\cite{Chambrion2009}. This is an alternative route to approximate
controllability, also for the closed waveguide. However, one has to exclude that some
resonance persists for all values of $c$, for which some information on the eigenvalues, such as
their asymptotic behaviour, is needed. Here this step is not necessary: it is sufficient to
verify~\ref{cond:i} and~\ref{cond:ii}, for which the eigenvalues need not be known.

This is possible because the controls have rank one. Indeed, \ref{cond:i} and~\ref{cond:ii} hold if
and only if no closed subspace of $\hil$, except $\{0\}$ and $\hil$, is invariant under
$\ee^{-\ii tH}$ for all $t\in\R$ and under $\proj{e_1},\dots,\proj{e_M}$. The analogous condition
is necessary for any choice of the control operators, but in general it is not sufficient: a
counterexample is given by two orthogonal components of a spin one, as drift and control operator
on $\C^3$.

\subsection{Proof of \texorpdfstring{Theorem~\ref{thm:criterion}}{Theorem 1}}\label{sec:proof}

The proof relies on three lemmas. The first is the recurrence property of drifts with pure point spectrum, which allows one to invert the free evolution~\cite{Bliss2014,Keyl2019}; we include its proof for completeness.

\begin{lemma}\label{lem:recurrence}
Let $A$ be a self-adjoint operator on $\hil$ having an orthonormal basis of eigenvectors. Then there is a sequence $s_n\to\infty$ such that $\ee^{-\ii s_nA}\to1$ strongly.
\end{lemma}
\begin{proof}
Let $(\phi_k)_k$ be an orthonormal basis of $\hil$, finite or countable, with
$A\phi_k=\lambda_k\phi_k$. Fix $n\geq1$, and consider the vectors
\begin{equation}
 w_q=\big(\ee^{-\ii qn\lambda_k}\big)_{k\leq n},\qquad q\in\N,
\end{equation}
where $k$ is restricted to the indices of the basis. Their entries have unit modulus, so
$(w_q)_{q\in\N}$ is a bounded sequence in a finite-dimensional space, and has a
convergent subsequence. 
In particular, there are integers $q_n<q_n'$, depending on $n$ but not on $k$, such that
$\norm{w_{q_n'}-w_{q_n}}\leq1/n$. Setting $s_n=(q_n'-q_n)n$, we have $s_n\geq n$ and,
for all $k\leq n$,
\begin{equation}
 |\ee^{-\ii s_n\lambda_k}-1|=|\ee^{-\ii q_n'n\lambda_k}-\ee^{-\ii q_nn\lambda_k}|\leq\frac1n .
\end{equation}
Hence $s_n\to\infty$ and, for every fixed $k$, $\ee^{-\ii s_nA}\phi_k\to\phi_k$ as
$n\to\infty$. As the operators $\ee^{-\ii s_nA}$ have unit norm and the linear span of
the $\phi_k$ is dense, the convergence holds strongly on $\hil$.
\end{proof}

In the proof of Theorem~\ref{thm:criterion} we will need to cancel the effect of the drift, and thus
to evolve backwards in time with $H$, whereas only positive times are available
in~\eqref{eq:system}. Lemma~\ref{lem:recurrence} allows us to recover the evolution at negative
times as a strong limit of evolutions at positive times.

The other two lemmas are finite-dimensional. Given a finite-dimensional complex Hilbert space $V$, we denote by $\mathfrak{u}(V)$ the
real Lie algebra of all skew-adjoint operators on $V$. If $W$ is a subspace of $V$, we
regard $\mathfrak{u}(W)$ as a subset of $\mathfrak{u}(V)$, by extending its elements by
zero to $W^\perp$.

\begin{lemma}\label{lem:twovectors}
Let $V$ be a finite-dimensional complex Hilbert space, and let
$\mathfrak{g}\subset\mathfrak{u}(V)$ be a real Lie algebra. Let $x,y\in V$ be linearly
independent, non-orthogonal unit vectors such that $\ii\proj{x},\ii\proj{y}\in\mathfrak{g}$.
Then $\mathfrak{u}(\spn\{x,y\})\subset\mathfrak{g}$.
\end{lemma}
\begin{proof}
As $\proj{y}$ does not depend on the phase of $y$, we can assume $\braket{x}{y}>0$. Consider
the operators
\begin{equation}
 A=\ketbra{x}{y}-\ketbra{y}{x},\qquad B=\ii\big(\ketbra{x}{y}+\ketbra{y}{x}\big).
\end{equation}
A direct computation gives
\begin{align}
 \big[\ii\proj{x},\ii\proj{y}\big]&=-\braket{x}{y}\,A,\\
 \big[\ii\proj{x},A\big]&=B-2\braket{x}{y}\,\ii\proj{x},
\end{align}
and therefore $A,B\in\mathfrak{g}$. Since $x$ and $y$ are linearly independent, so are the
four operators $\ii\proj{x}$, $\ii\proj{y}$, $A$ and $B$. As the real vector space
$\mathfrak{u}(\spn\{x,y\})$ has dimension four, they span it.
\end{proof}

We say that a finite set of vectors is \emph{connected} if it cannot be split into two nonempty subsets orthogonal to each other. For adjacency matrices of graphs, a statement closely related to the next lemma is proved in~\cite{Godsil2010}.

\begin{lemma}\label{lem:algebra}
Let $\{v_1,\dots,v_n\}$ be a connected set of nonzero vectors, and let $V$ be its linear
span. Then every unitary operator on $V$ is a limit of finite products of operators
$\ee^{-\ii\tau\proj{v_k}}$, with $\tau\in\R$ and $k\in\{1,\dots,n\}$.
\end{lemma}
\begin{proof}
We can assume that $v_1,\dots,v_n$ are unit vectors. Let $G$ be the closure of the group
of all finite products of the operators in the statement, which is also a group. We have to
prove that $G=\U(V)$.

Let $\mathfrak{g}$ be the set of all $X\in\mathfrak{u}(V)$ such that $\ee^{tX}\in G$ for
all $t\in\R$. Clearly, $\ii\proj{v_k}\in\mathfrak{g}$ for all $k$. We show that
$\mathfrak{g}$ is a real Lie algebra. Let $X,Y\in\mathfrak{g}$. Then $\mathfrak{g}$ contains
all real multiples of $X$, and it contains $X+Y$ since
$\ee^{t(X+Y)}=\lim_{m\to\infty}(\ee^{tX/m}\ee^{tY/m})^m$. It is thus a real vector space,
and it is closed, being finite-dimensional. Moreover, $\ee^{sX}Y\ee^{-sX}\in\mathfrak{g}$
for all $s\in\R$, because its exponentials are $\ee^{sX}\ee^{tY}\ee^{-sX}\in G$. Taking the
derivative at $s=0$, we find $[X,Y]\in\mathfrak{g}$. We will prove that
$\mathfrak{g}=\mathfrak{u}(V)$. This implies $G=\U(V)$, since every unitary operator on $V$
is of the form $\ee^X$ for some $X\in\mathfrak{u}(V)$.

Let $W$ be a subspace of maximal dimension among all subspaces of $V$ which contain $v_1$
and satisfy $\mathfrak{u}(W)\subset\mathfrak{g}$. Such subspaces exist, as
$\mathfrak{u}(\C v_1)=\R\,\ii\proj{v_1}$. We assume that $W\neq V$, and show that
$\mathfrak{u}(W\oplus\C z)\subset\mathfrak{g}$ for some unit vector $z\in W^\perp$. This
contradicts the maximality of $W$, and thus proves that $W=V$.

We first choose $z$. The vectors $v_1,\dots,v_n$ are not all in $W$, as they span
$V\neq W$, while $v_1\in W$. By connectedness, those in $W$ and those not in $W$ cannot be
orthogonal to each other. Hence there is $v_k\notin W$ which is not orthogonal to $W$, and
we can write $v_k=\alpha x+\beta z$, with $x\in W$ and $z\in W^\perp$ unit vectors and
$\alpha,\beta\neq0$.

Every element of $\mathfrak{u}(W\oplus\C z)$ is of the form
\begin{equation}
 X+\ii a\proj{z}+b\big(\ketbra{w}{z}-\ketbra{z}{w}\big),
\end{equation}
with $X\in\mathfrak{u}(W)$, $a,b\in\R$, and $w\in W$ a unit vector. The first term is in
$\mathfrak{g}$ by assumption, and the other two belong to $\mathfrak{u}(\spn\{w,z\})$. It
is therefore sufficient to prove that $\mathfrak{u}(\spn\{w,z\})\subset\mathfrak{g}$ for
every unit vector $w\in W$.

To this end, we apply Lemma~\ref{lem:twovectors} to the unit vectors $w$ and
$\alpha w+\beta z$, which are linearly independent and not orthogonal, and whose span is
$\spn\{w,z\}$. We have to verify that $\ii\proj{w}$ and $\ii\proj{\alpha w+\beta z}$ are in
$\mathfrak{g}$. The former is in $\mathfrak{u}(W)\subset\mathfrak{g}$. If $w=x$, the latter
is $\ii\proj{v_k}$, which is in $\mathfrak{g}$ as well. We reduce the general case to this
one by rotating $x$ into $w$. Let $R$ be a unitary operator on $V$ which maps $W$ onto
itself, acts as the identity on $W^\perp$, and satisfies $Rx=w$. Then
$Rv_k=\alpha w+\beta z$, and therefore
\begin{equation}
 \ii\proj{\alpha w+\beta z}=R\,\ii\proj{v_k}R^*.
\end{equation}
By diagonalising the restriction of $R$ to $W$, we can write $R=\ee^{Y}$ for some
$Y\in\mathfrak{u}(W)$. As $\mathfrak{u}(W)\subset\mathfrak{g}$ by the choice of $W$, the
definition of $\mathfrak{g}$ implies $R\in G$.  The
exponentials of the operator above, $R\,\ee^{\ii t\proj{v_k}}R^*$ with $t\in\R$, are thus
in $G$, which means that the operator is in $\mathfrak{g}$. Hence
$\mathfrak{u}(\spn\{w,z\})\subset\mathfrak{g}$ by Lemma~\ref{lem:twovectors}, which concludes
the proof.
\end{proof}

\begin{proof}[Proof of Theorem~\ref{thm:criterion}]
The elements of $\U_{u_0}$ are the propagators of~\eqref{eq:system} corresponding to a
particular class of controls. Hence, if $\U_{u_0}$ is dense in $\U(\hil)$, so is the
larger set of all propagators. This proves that (b) implies (a).

By Remark~\ref{rem:simultaneous}, (a) implies (d). We prove that (d) implies (c). It is sufficient
to show that, if~\ref{cond:i} or~\ref{cond:ii} fails, there is an orthogonal projection $P$,
different from $0$ and $1$, which commutes with all the propagators of~\eqref{eq:system}. Indeed,
given normalised vectors $\psi\in\ran P$ and $\chi\in\ker P$, we then have $U(T)\psi\in\ran P$, and
hence $\norm{U(T)\psi-\chi}=\sqrt2$, for all $T\geq0$ and all controls, against (d). 
Suppose that~\ref{cond:i} fails, and let $\phi$ be a normalised eigenvector of $H$ orthogonal to
all the $e_j$. Then $\phi$ is an eigenvector of all the propagators
of~\eqref{eq:system}, which thus commute with $\proj{\phi}$. This projection is not the
identity, as $\phi$ is orthogonal to $e_1\neq0$.
Suppose now that~\ref{cond:ii} fails for a partition $I,I'$, and let $\hil_I$ be the closed linear
span of $\{\ee^{-\ii tH}e_j:t\in\R,\ j\in I\}$. This subspace contains $e_j$ for
$j\in I$, is orthogonal to $e_{j'}$ for $j'\in I'$, and is invariant under
$\ee^{-\ii tH}$ for all $t\in\R$. Let $P$ be the orthogonal projection onto $\hil_I$, which is neither $0$ nor $1$. As
$\hil_I$ is invariant under $\ee^{-\ii tH}$ for all $t\in\R$, and hence also under its
adjoint, $P$ commutes with $\ee^{-\ii tH}$. Moreover, $Pe_j=e_j$ for $j\in I$ and
$Pe_{j'}=0$ for $j'\in I'$, so that $P$ commutes with all the operators $\proj{e_j}$. By
the Dyson expansion, $P$ commutes with all the propagators of~\eqref{eq:system}.

It remains to prove that (c) implies (b). Fix $u_0\neq0$, and let $S$ be the closure of
$\U_{u_0}$ in $\U(\hil)$ in the strong topology. We have to prove that $S=\U(\hil)$. Let
\begin{equation}
 \mathcal{O}=\{\ee^{-\ii tH}e_j:\ t\in\R,\ j=1,\dots,M\}.
\end{equation}
The proof is organised as follows:
\begin{enumerate}[label=\arabic*.]
 \item using Lemma~\ref{lem:recurrence}, we show that $S$ contains the operators
 $\ee^{-\ii\tau\proj{v}}$ for all $\tau\in\R$ and $v\in\mathcal{O}$;
 \item using condition~\ref{cond:ii}, we show that every finite subset of $\mathcal{O}$ is
 contained in a finite connected subset of $\mathcal{O}$;
 \item using Lemma~\ref{lem:algebra}, we deduce that, if $V$ is the linear span of a
 finite connected subset of $\mathcal{O}$, then $S$ contains all the unitary operators
 which leave $V$ invariant and act as the identity on $V^\perp$;
 \item using condition~\ref{cond:i}, we show that the linear span of $\mathcal{O}$ is dense in
 $\hil$;
 \item we combine the previous steps to approximate any unitary operator on $\hil$ with
 elements of $S$ in the strong operator topology.
\end{enumerate}

\emph{Step 1.} As multiplication is jointly strongly continuous on $\U(\hil)$, the set $S$ is closed
under products. By definition, $S$ contains $\ee^{-\ii tH}$ and $\ee^{-\ii t(H+u_0\proj{e_j})}$ for all
$t\geq0$. We show that $\ee^{\ii tH}\in S$ for all $t\geq0$ as well. Let $s_n$ be the sequence given
by Lemma~\ref{lem:recurrence} for $A=H$. For $n$ large enough we have $s_n-t\geq0$, and hence
$\ee^{-\ii(s_n-t)H}\in S$. As $\ee^{-\ii(s_n-t)H}=\ee^{\ii tH}\,\ee^{-\ii s_nH}\to\ee^{\ii tH}$
strongly and $S$ is closed, the claim follows.

The operators $H+u_0\proj{e_j}$ and $-H$ are self-adjoint on the same domain, on which
their sum coincides with the bounded operator $u_0\proj{e_j}$, and is thus essentially
self-adjoint. By the Trotter product formula~\cite[Theorem~VIII.31]{ReedSimon1},
\begin{equation}
 \ee^{-\ii tu_0\proj{e_j}}=\lim_{n\to\infty}\Big(\ee^{-\ii\frac tn(H+u_0\proj{e_j})}\,\ee^{\ii\frac tnH}\Big)^n
\end{equation}
strongly, for all $t\geq0$, and all the factors on the right-hand side are in $S$. As
$\ee^{-\ii\tau\proj{e_j}}$ is a $2\pi$-periodic function of $\tau$, we conclude that
$\ee^{-\ii\tau\proj{e_j}}\in S$ for all $\tau\in\R$. Let now $v\in\mathcal{O}$, that
is, $v=\ee^{-\ii tH}e_j$ for some $t\in\R$ and $j\in\{1,\dots,M\}$. Then
$\proj{v}=\ee^{-\ii tH}\proj{e_j}\ee^{\ii tH}$, and therefore
\begin{equation}
 \ee^{-\ii\tau\proj{v}}=\ee^{-\ii tH}\,\ee^{-\ii\tau\proj{e_j}}\,\ee^{\ii tH}\in S
 \qquad\text{for all }\tau\in\R,
\end{equation}
since all three factors are in $S$.

\emph{Step 2.} It is sufficient to prove that any two elements of $\mathcal{O}$
are joined by a chain, that is, a finite sequence of elements of $\mathcal{O}$ in which
consecutive vectors are not orthogonal: adding to a given finite subset of $\mathcal{O}$ the
chains joining all pairs of its elements, we obtain a finite set, which is connected.

Consider first two vectors $\ee^{-\ii tH}e_j$ and $\ee^{-\ii t'H}e_j$ with the same $j$.
Their scalar product is $\braket{e_j}{\ee^{-\ii(t'-t)H}e_j}$, which is a continuous
function of $t'-t$ and equals $1$ for $t'=t$. Hence there is $\delta>0$ such that they are
not orthogonal whenever $|t-t'|\leq\delta$. For arbitrary $t,t'$, a chain is obtained by
dividing the interval between $t$ and $t'$ into finitely many intervals of length at most
$\delta$.

Consider now two different indices. Fix $j$, and let $I$ be the set of all indices $i$
such that $e_i$ is joined to $e_j$ by a chain. Suppose that $I\neq\{1,\dots,M\}$. As
$j\in I$, condition~\ref{cond:ii} applied to $I$ and its complement gives $i\in I$, $i'\notin I$
and $s\in\R$ such that $\braket{e_i}{\ee^{-\ii sH}e_{i'}}\neq0$. Then $e_j$ is joined to
$e_i$ by definition of $I$; $e_i$ and $\ee^{-\ii sH}e_{i'}$ are not orthogonal; and
$\ee^{-\ii sH}e_{i'}$ is joined to $e_{i'}$ by the previous case. Hence $e_{i'}$ is joined
to $e_j$, against $i'\notin I$. This proves that $I=\{1,\dots,M\}$, i.e.\ that $e_j$ and
$e_{j'}$ are joined by a chain for all $j,j'$. Finally, by the previous case,
$\ee^{-\ii tH}e_j$ is joined to $e_j$, and $e_{j'}$ to $\ee^{-\ii t'H}e_{j'}$, for all
$t,t'\in\R$. Any two elements of $\mathcal{O}$ are therefore joined by a chain.

\emph{Step 3.} Let $V$ be the linear span of a finite connected subset of $\mathcal{O}$. By
Lemma~\ref{lem:algebra}, every unitary operator on $V$, extended by the identity to
$V^\perp$, is a limit of finite products of operators $\ee^{-\ii\tau\proj{v}}$ with
$\tau\in\R$ and $v\in\mathcal{O}$. These are in $S$ by Step~1. As $S$ is closed under
products and limits, the claim follows.

\emph{Step 4.} Let $\mathcal{N}$
be the orthogonal complement of $\mathcal{O}$. If $\phi\in\mathcal{N}$ and
$v\in\mathcal{O}$, then $\braket{v}{\ee^{-\ii tH}\phi}=\braket{\ee^{\ii tH}v}{\phi}=0$ for
all $t\in\R$, since $\ee^{\ii tH}v\in\mathcal{O}$. Thus $\mathcal{N}$ is invariant under
$\ee^{-\ii tH}$ for all $t\in\R$, and the restriction of $H$ to $\mathcal{N}$ is a
self-adjoint operator with compact resolvent. If $\mathcal{N}\neq\{0\}$, then $\mathcal{N}$
contains an eigenvector of $H$. As $e_1,\dots,e_M\in\mathcal{O}$, this eigenvector is
orthogonal to all of them, against~\ref{cond:i}. Hence $\mathcal{N}=\{0\}$, which is the claim.

\emph{Step 5.} Let $\phi_1,\dots,\phi_n$ and $\chi_1,\dots,\chi_n$ be two orthonormal
families in $\hil$, and let $\delta>0$. As $S$ is closed, by Remark~\ref{rem:simultaneous}
it is sufficient to find $Z\in S$ such that $\norm{Z\phi_i-\chi_i}\leq2\delta$ for all $i$.

By Step~4 and the Gram--Schmidt procedure, there are two orthonormal families
$\phi_1',\dots,\phi_n'$ and $\chi_1',\dots,\chi_n'$ in the linear span of $\mathcal{O}$ such
that $\norm{\phi_i-\phi_i'}\leq\delta$ and $\norm{\chi_i-\chi_i'}\leq\delta$ for all $i$.
These vectors are linear combinations of finitely many elements of $\mathcal{O}$, which, by
Step~2, are contained in a finite connected subset of $\mathcal{O}$. Let $V$ be the linear
span of this subset. As both families are orthonormal and contained in $V$, there is a
unitary operator $Z$ which leaves $V$ invariant, acts as the identity on $V^\perp$, and
satisfies $Z\phi_i'=\chi_i'$ for all $i$. By Step~3, $Z\in S$. Moreover,
\begin{equation}
 \norm{Z\phi_i-\chi_i}\leq\norm{Z(\phi_i-\phi_i')}+\norm{\chi_i'-\chi_i}\leq2\delta
\end{equation}
for all $i$, which concludes the proof.
\end{proof}

\subsection{Reduction to one control}

By Theorem~\ref{thm:criterion}, it is sufficient to switch on one control at a time, but
in general all of them must be used. Indeed, if all the controls but $u_1$ are switched off,
i.e.\ $u_2=\ldots=u_M=0$, by Corollary~\ref{cor:cyclic} the system is approximately
controllable if and only if $e_1$ is cyclic for $H$. In particular, all the eigenvalues of $H$ must
then be simple, whereas conditions~\ref{cond:i} and~\ref{cond:ii} allow for multiplicities up to $M$, see
Remark~\ref{rem:spectral}.

Suppose now that the other controls, instead of being switched off, are kept constant, i.e.\
$u_j=s_j$ for $j=2,\dots,M$. The drift $H$ is then replaced by
$H+\sum_{j=2}^Ms_j\proj{e_j}$. This operator has compact resolvent as well: if $A$ is a
self-adjoint operator with compact resolvent and $B$ is a bounded self-adjoint operator, then the
resolvent identity
\begin{equation}\label{eq:resolvent}
 (A+B-z)^{-1}=(A-z)^{-1}-(A-z)^{-1}B\,(A+B-z)^{-1},\qquad z\in\C\setminus\R,
\end{equation}
shows that $A+B$ has compact resolvent, as both terms on the right-hand side are compact. By
Corollary~\ref{cor:cyclic}, it is thus for this operator that $e_1$ has to be cyclic. We show that, under conditions~\ref{cond:i} and~\ref{cond:ii}, this is the case for almost every choice of
$s_2,\dots,s_M$, so that one control is sufficient.

\begin{proposition}\label{prop:onecontrol}
Let $M\geq2$. Given $(s_2,\dots,s_M)\in\R^{M-1}$, consider the control system
\begin{equation}\label{eq:onecontrol}
 \ii\frac{\dd}{\dd t}\psi(t)=\Big(H+\sum_{j=2}^Ms_j\proj{e_j}+u_1(t)\proj{e_1}\Big)\psi(t).
\end{equation}
The following statements are equivalent:
\begin{enumerate}
 \item the system~\eqref{eq:system} is approximately controllable, i.e.\ conditions~\ref{cond:i}
 and~\ref{cond:ii} of Theorem~\ref{thm:criterion} hold;
 \item the system~\eqref{eq:onecontrol} is approximately controllable for almost every
 $(s_2,\dots,s_M)\in\R^{M-1}$ with respect to the Lebesgue measure;
 \item the system~\eqref{eq:onecontrol} is approximately controllable for at least one
 $(s_2,\dots,s_M)\in\R^{M-1}$.
\end{enumerate}
If $M=2$ and these statements hold, then~\eqref{eq:onecontrol} is approximately controllable
for all but at most countably many $s_2\in\R$.
\end{proposition}

In other words, if $M$ controls are sufficient, then one is, for almost every choice of the
static amplitudes of the others; if they are not, then one is not sufficient for any choice.

\begin{remark}\label{rem:exceptional}
In statement (b) of Proposition~\ref{prop:onecontrol}, ``almost every'' cannot be replaced by
``every'': even if~\eqref{eq:system} is approximately controllable, there may be exceptional
values of $(s_2,\dots,s_M)$ for which~\eqref{eq:onecontrol} is not. For instance, let $\hil=\C^2$, $e_1=(1,0)$, $e_2=(1,1)/\sqrt2$,
and $H=-a\proj{e_2}$ for some $a\in\R$. Conditions~\ref{cond:i} and~\ref{cond:ii} hold, since $e_1$ and $e_2$
span $\C^2$ and are not orthogonal. The drift of~\eqref{eq:onecontrol} is
$(s_2-a)\proj{e_2}$. If $s_2\neq a$, its eigenvectors are proportional to $(1,1)$ and
$(1,-1)$, neither of which is orthogonal to $e_1$, and~\eqref{eq:onecontrol} is approximately
controllable by Corollary~\ref{cor:cyclic}. If $s_2=a$, the drift is zero, $e_1$ is not
cyclic, and~\eqref{eq:onecontrol} is not approximately controllable.
\end{remark}

The proof of Proposition~\ref{prop:onecontrol} is based on a lemma which allows us to
eliminate the vectors $e_M,\dots,e_2$ one at a time. Given a self-adjoint operator $A$ with
compact resolvent, we set
\begin{equation}\label{eq:green}
 G^A_{jj'}(z)=\braket{e_j}{(A-z)^{-1}e_{j'}},
\end{equation}
which is a meromorphic function on $\C$ with poles in the spectrum of $A$. Taking Laplace
transforms, $G^A_{jj'}$ vanishes identically if and only if
$\braket{e_j}{\ee^{-\ii tA}e_{j'}}=0$ for all $t\in\R$.

\begin{lemma}\label{lem:elimination}
Let $A$ be a self-adjoint operator on $\hil$ with compact resolvent, let
$e_1,\dots,e_p\in\hil$ be unit vectors, with $p\geq2$, and, for every $q=2,\dots,p$, let
$n(q)\in\{1,\dots,q-1\}$. Suppose that
\begin{enumerate}
 \item no eigenvector of $A$ is orthogonal to all of $e_1,\dots,e_p$;
 \item $G^A_{n(q)q}\not\equiv0$ for all $q=2,\dots,p$.
\end{enumerate}
Then, for all but at most countably many $s\in\R$, the operator $A_s=A+s\proj{e_p}$ has the
same properties with $p-1$ in place of $p$, that is, no eigenvector of $A_s$ is orthogonal to
all of $e_1,\dots,e_{p-1}$, and $G^{A_s}_{n(q)q}\not\equiv0$ for all $q=2,\dots,p-1$.
\end{lemma}
\begin{proof}
Let $s\neq0$, and let $\phi$ be an eigenvector of $A_s$, with eigenvalue $E$, orthogonal to $e_1,\dots,e_{p-1}$. Then $\braket{e_p}{\phi}\neq0$, as otherwise $\phi$ would be an eigenvector of $A$ orthogonal to $e_1,\dots,e_p$, against (a). We normalise $\phi$ so that $\braket{e_p}{\phi}=1$, and obtain
\begin{equation}\label{eq:eigs}
 (A-E)\phi=-s\,e_p.
\end{equation}
Let $P_E$ be the projection onto $\ker(A-E)$, which may be trivial, and let $R_E$ be the inverse of $A-E$ on $(\ker(A-E))^\perp$, extended by zero to $\ker(A-E)$. By~\eqref{eq:eigs}, $P_Ee_p=0$ and $\phi=-sR_Ee_p+P_E\phi$. Taking the scalar product with $e_p$ gives
\begin{equation}
 1=-s\,\braket{e_p}{R_Ee_p},
\end{equation}
so that $s$ is uniquely determined by $E$. It is therefore sufficient to show that the
eigenvalues $E$ obtained in this way, for all possible values of $s$, belong to a single
countable set, which depends only on $A$ and $e_1,\dots,e_p$. If $E$ is in the spectrum of $A$, there is nothing to prove, since the latter is countable.
Suppose then that $E$ is not in the spectrum of $A$. By~\eqref{eq:eigs},
$\phi=-s(A-E)^{-1}e_p$, and therefore, by~\eqref{eq:green},
\begin{equation}
 \braket{e_{n(p)}}{\phi}=-s\,\braket{e_{n(p)}}{(A-E)^{-1}e_p}=-s\,G^A_{n(p)p}(E).
\end{equation}
On the other hand, $\phi$ is orthogonal to $e_1,\dots,e_{p-1}$, and in particular to
$e_{n(p)}$, as $n(p)\leq p-1$. Since $s\neq0$, $E$ is a zero of $G^A_{n(p)p}$. By (b), this
is a meromorphic function which does not vanish identically, and has thus at most countably
many zeros. This proves the first property of $A_s$.

Let now $2\leq q\leq p-1$. By the resolvent identity~\eqref{eq:resolvent} with $B=s\proj{e_p}$,
\begin{equation}
 G^{A_s}_{n(q)q}(z)=G^A_{n(q)q}(z)-\frac{s\,G^A_{n(q)p}(z)\,G^A_{pq}(z)}{1+s\,G^A_{pp}(z)}.
\end{equation}
If this function vanishes identically, then
\begin{equation}
 G^A_{n(q)q}+s\big(G^A_{n(q)q}G^A_{pp}-G^A_{n(q)p}G^A_{pq}\big)\equiv0 .
\end{equation}
As $G^A_{n(q)q}\not\equiv0$ by (b), for each $q$ this can happen for at most one value of $s$,
which proves the second property.
\end{proof}

\begin{proof}[Proof of Proposition~\ref{prop:onecontrol}]
Clearly, (b) implies (c). If (c) holds, then~\eqref{eq:system} is approximately controllable
as well, since the propagators of~\eqref{eq:onecontrol} are propagators of~\eqref{eq:system}
corresponding to the constant controls $u_j=s_j$, $j=2,\dots,M$. This proves (a). It remains
to prove that (a) implies (b).

Condition~\ref{cond:ii} states that, for every partition of $\{1,\dots,M\}$ into two
nonempty sets $I,I'$, there are $j\in I$ and $j'\in I'$ such that $G^H_{jj'}\not\equiv0$. We
use this to relabel $e_2,\dots,e_M$ in such a way that, for every $p=2,\dots,M$, there is an
index $n(p)<p$ such that
\begin{equation}\label{eq:ordering}
 G^H_{n(p)p}\not\equiv0 .
\end{equation}
This is not restrictive, as neither conditions~\ref{cond:i} and~\ref{cond:ii} nor the statement depend on the
order of $e_2,\dots,e_M$.
The relabelling is constructed inductively. Suppose that the first $p-1$ vectors have been
chosen, starting with $e_1$. By condition~\ref{cond:ii}, applied to the set of their indices and its
complement, at least one of the remaining vectors is linked to one of them in the sense
of~\eqref{eq:ordering}; we choose it as the $p$-th vector.

By condition~\ref{cond:i} and~\eqref{eq:ordering}, $H$ satisfies the assumptions of Lemma~\ref{lem:elimination} with $p=M$. Hence, for all but countably many $s_M\in\R$, the operator $H+s_M\proj{e_M}$, which also has compact resolvent, satisfies them with $p=M-1$, and we can apply the lemma again. Repeating the argument up to $p=2$, we find that, for all but countably many $s_M$, for all but countably many $s_{M-1}$ (depending on $s_M$), and so on, no eigenvector of $H+\sum_{j=2}^Ms_j\proj{e_j}$ is orthogonal to $e_1$, i.e.\ $e_1$ is cyclic for this operator. By Corollary~\ref{cor:cyclic}, this is equivalent to the approximate controllability of~\eqref{eq:onecontrol}.

If $M=2$, the proof is complete. Let $M>2$. For $s=(s_2,\dots,s_M)\in\R^{M-1}$, set
$B_s=H+\sum_{j=2}^Ms_j\proj{e_j}$, and let $\mathcal{E}\subset\R^{M-1}$ be the set of all $s$ for which
$e_1$ is not cyclic for $B_s$. We have shown that, at each step, the values of $s_j$ to be
excluded are at most countably many. However, they depend on the values of $s_{j+1},\dots,s_M$
already chosen, which range over an uncountable set; therefore, $\mathcal{E}$ is not countable in
general. Nevertheless, if $\mathcal{E}$ is a Borel set, then it has zero Lebesgue measure by Tonelli's
theorem, since the integral of its indicator function, first in $s_2$, then in $s_3$, and so
on, vanishes.

It remains to show that $\mathcal{E}$ is a Borel set. By definition, $s\notin\mathcal{E}$ if and only if the
finite linear combinations of the vectors $\ee^{-\ii tB_s}e_1$, $t\in\R$, are dense in $\hil$.
Let $(g_m)_{m\geq1}$ be a dense sequence in $\hil$. Then
\begin{equation}\label{eq:borel}
 \R^{M-1}\setminus\mathcal{E}
 =\bigcap_{m,n\geq1}\ \bigcup_{r,t,c}
 \Big\{s:\Big\lVert g_m-\sum_{k=1}^rc_k\,\ee^{-\ii t_kB_s}e_1\Big\rVert<\frac1n\Big\},
\end{equation}
where the union is over all $r\geq1$, $t\in\R^r$ and $c\in\C^r$. By Duhamel's formula,
\begin{equation}
 \norm{\ee^{-\ii tB_s}-\ee^{-\ii tB_{s'}}}\leq|t|\sum_{j=2}^M|s_j-s_j'|,\qquad s,s'\in\R^{M-1},
\end{equation}
so that the norm in~\eqref{eq:borel} depends continuously on $s$. Each of the sets in braces is
thus open, and so is their union for fixed $m$ and $n$. Hence $\R^{M-1}\setminus\mathcal{E}$ is a
countable intersection of open sets, and $\mathcal{E}$ is a Borel set.
\end{proof}

\subsection{Control time}\label{sec:time}

The results above give approximate controllability under rather mild conditions, but no estimate
of the control time, which, in the proof of Theorem~\ref{thm:criterion}, depends on the
recurrence times of Lemma~\ref{lem:recurrence}. They are thus large-time results. In general,
this may only be a limitation of the proof: there are bilinear Schr\"odinger equations which are
approximately controllable in arbitrarily small time~\cite{Boussaid2012,BeauchardPozzoli2025},
while for others the control time cannot be arbitrarily small, even if the controls are
arbitrarily large~\cite{Beauchard2014,Beauchard2018}; see also~\cite{Beschastnyi2021} for a relation with the small-time controllability of the
corresponding classical systems. We show that the control time can never be arbitrarily small
for~\eqref{eq:system} if the dimension of $\hil$ is larger than $M$. The obstruction is encoded in the structure of the system: the controls, however large, vanish
on all the states orthogonal to $e_1,\dots,e_M$. These states can thus be controlled only
indirectly: they must first acquire a component along some of the vectors $e_1,\dots,e_M$, and
this is only possible through the drift, at a rate which does not depend on the controls. In finite
dimension, lower bounds on the control time due to the drift are known as \emph{quantum speed
limits}, see~\cite{Arenz2017,Burgarth2022,Johnsson2023}.

\begin{proposition}\label{prop:time}
Let $\phi$ be in the domain of $H$ and orthogonal to all of $e_1,\dots,e_M$. Then, for all
$E\in\R$, all $T\geq0$ and all controls, the propagator of~\eqref{eq:system} satisfies
\begin{equation}\label{eq:time}
 \norm{U(T)\phi-\ee^{-\ii TE}\phi}\leq T\,\norm{(H-E)\phi}.
\end{equation}
\end{proposition}
\begin{proof}
As $\phi$ is in the domain of $H$, the function $t\mapsto U(t)^*\phi$ is locally absolutely
continuous. Since $\proj{e_j}\phi=0$ for all $j$, for almost every $t$ we have
\begin{equation}
 \frac{\dd}{\dd t}\,\ee^{-\ii tE}U(t)^*\phi=\ii\,\ee^{-\ii tE}U(t)^*(H-E)\phi .
\end{equation}
Integrating on $[0,T]$, we find $\norm{\ee^{-\ii TE}U(T)^*\phi-\phi}\leq T\,\norm{(H-E)\phi}$.
As $U(T)$ is unitary, the left-hand side equals that of~\eqref{eq:time}.
\end{proof}

In particular, taking $E=0$, if $\phi$ is steered to a distance at most $\delta$ from a state
$\chi\in\hil$ in a time $T$, then
\begin{equation}
 T\,\norm{H\phi}\geq\norm{\phi-\chi}-\delta .
\end{equation}
This bound does not depend on the controls. If the dimension of $\hil$ is larger than $M$, the
domain of $H$ contains nonzero vectors orthogonal to $e_1,\dots,e_M$; hence, \eqref{eq:system}
is never approximately controllable in arbitrarily small time. Neither the compactness of the
resolvent of $H$ nor the particular form of the controls plays a role here:
Proposition~\ref{prop:time} holds, with the same proof, for every self-adjoint operator $H$, and
for all locally integrable controls with values in the bounded self-adjoint operators which
vanish on $\phi$.

\section{The closed waveguide}\label{sec:ring}

\subsection{The model}

We consider $N$ two-level emitters interacting with a massive, structured scalar boson field
in the rotating-wave approximation, as described by the spin--boson models studied
in~\cite{Lonigro2022,Lonigro2023}. As the total number of excitations is conserved, we can
restrict to the sector with one excitation: either one of the emitters is excited and the
field is in the vacuum, or all the emitters are in their ground state and the field contains
one boson. The model then reduces to a Friedrichs--Lee
model~\cite{Lee1954,Friedrichs1948,Facchi2021,Lonigro2022selfenergy}. This is the setting in which emitters in
waveguides are studied in~\cite{Facchi2019,Lonigro2021,Lonigro2021ring,Ammara2025}. We first
define the model for a generic boson field.

Let $(X,\mu)$ be a $\sigma$-finite measure space, and let $\omega:X\to[m,\infty)$ be a
measurable function, the dispersion relation of the bosons, with $m>0$. We denote by the same
symbol the corresponding multiplication operator on $L^2(X,\mu)$, with domain $\dom(\omega)$. The
Hilbert space is $\hil=\C^N\oplus L^2(X,\mu)$: in a state $(a,\xi)$, $a_j$ is the amplitude of the
$j$-th emitter being excited, and $\xi$ is the wavefunction of the boson. Let
$\varepsilon_1,\dots,\varepsilon_N\in\R$ be the frequencies of the emitters, and let the form
factors $F_1,\dots,F_N$, which describe their coupling with the field, be measurable functions
on $X$ such that
\begin{equation}\label{eq:formfactors}
 \omega^{-1/2}F_j\in L^2(X,\mu),\qquad j=1,\dots,N.
\end{equation}
We do not require $F_j\in L^2(X,\mu)$, which does not hold for the waveguides considered below: we
thus allow for ultraviolet divergences, which are however mild enough not to require a
renormalisation of the self-energy, cf.~\cite{LillLonigro2025} for a general treatment of such divergences. For this
reason, we define the model through its quadratic form. For $\xi\in\dom(\omega^{1/2})$ we
write $\braket{F_j}{\xi}=\int_X\overline{F_j}\,\xi\,\dd\mu$, which is finite
by~\eqref{eq:formfactors}. We consider the quadratic form
\begin{equation}\label{eq:form}
 h[(a,\xi)]=\sum_{j=1}^N\varepsilon_j|a_j|^2+\norm{\omega^{1/2}\xi}^2+2\operatorname{Re}\sum_{j=1}^N\overline{a_j}\,\braket{F_j}{\xi},
\end{equation}
with domain $\C^N\oplus\dom(\omega^{1/2})$. The vectors of the canonical basis of $\C^N$ are
denoted by $e_1,\dots,e_N$, and identified with $(e_j,0)\in\hil$.

The properties of the model that we need are collected in the following lemma. We refer to~\cite{Facchi2021} for a complete
description of its domain and resolvent, and~\cite{Lonigro2022,Lonigro2023} (also cf.~\cite{Cacciapuoti2026}) for the analogous results on the corresponding spin--boson model.

\begin{lemma}\label{lem:hamiltonian}
Under the assumptions above:
\begin{enumerate}
 \item the form $h$ is closed and bounded from below, and the associated self-adjoint
 operator $H$ has compact resolvent whenever $\omega$ does;
 \item given $\xi\in L^2(X,\mu)$, the vector $(0,\xi)$ is in the domain of $H$ if and only if
 $\xi\in\dom(\omega)$, and in this case
 \begin{equation}\label{eq:action}
  H(0,\xi)=\big((\braket{F_j}{\xi})_{j=1}^N,\ \omega\xi\big).
 \end{equation}
\end{enumerate}
\end{lemma}
\begin{proof}
For $\lambda>0$ and every $\xi\in\dom(\omega^{1/2})$, by the Cauchy--Schwarz inequality,
\begin{align}
 2|\overline{a_j}\braket{F_j}{\xi}|
 &\leq2\,\norm{(\omega+\lambda)^{-1/2}F_j}\,|a_j|\,\norm{(\omega+\lambda)^{1/2}\xi}\notag\\
 &\leq\norm{(\omega+\lambda)^{-1/2}F_j}\big(|a_j|^2+\norm{(\omega+\lambda)^{1/2}\xi}^2\big),
\end{align}
and $\norm{(\omega+\lambda)^{-1/2}F_j}\to0$ as $\lambda\to\infty$ by dominated convergence. The last term in~\eqref{eq:form} is thus infinitesimally form-bounded with respect to the first two, and $h$ is closed and bounded from below by the KLMN theorem. Moreover, the form norm is equivalent to $(a,\xi)\mapsto(\norm{a}^2+\norm{\omega^{1/2}\xi}^2)^{1/2}$. If $\omega$ has compact resolvent, the form domain is thus compactly embedded in $\hil$, which proves (a).

By the representation theorem, $(0,\xi)$ is in the domain of $H$, with $H(0,\xi)=(b,\eta)$, if and only if $\xi\in\dom(\omega^{1/2})$ and
\begin{equation}
 \sum_{j=1}^N\overline{a_j}\,\braket{F_j}{\xi}+\braket{\omega^{1/2}\zeta}{\omega^{1/2}\xi}
 =\sum_{j=1}^N\overline{a_j}\,b_j+\braket{\zeta}{\eta}
\end{equation}
for all $a\in\C^N$ and $\zeta\in\dom(\omega^{1/2})$. This is equivalent to $\xi\in\dom(\omega)$, $\eta=\omega\xi$, and $b_j=\braket{F_j}{\xi}$ for all $j$, which proves (b).
\end{proof}

\subsection{Controllability}

We now consider $N$ emitters in a closed waveguide of length $L>0$, at distinct points
$x_1,\dots,x_N\in[0,L)$, interacting with a single transverse mode of the photon field confined
in it. As shown in~\cite{Lonigro2021ring}, this is described by a
Friedrichs--Lee model as above, where $X=\Z$ with the counting measure, so that
$L^2(X,\mu)=\ell^2(\Z)$, and $l\in\Z$ labels the longitudinal modes, with wavenumbers $2\pi l/L$.
We assume the following:
\begin{itemize}
 \item $\omega_{-l}=\omega_l$ for all $l\in\Z$, the sequence $(\omega_l)_{l\geq0}$ is strictly
 increasing, $\omega_0>0$, and $\omega_l\to\infty$ as $l\to\infty$;
 \item the form factors are $F_j(l)=f_l\,\ee^{-2\pi\ii lx_j/L}$, with $f_l\neq0$ for all
 $l\in\Z$ and $\sum_l|f_l|^2/\omega_l<\infty$.
\end{itemize}
Specifically, in~\cite{Lonigro2021ring} we have
\begin{equation}\label{eq:ringexample}
 \omega_l=\sqrt{\Big(\frac{2\pi l}{L}\Big)^2+m^2},\qquad f_l=\sqrt{\frac{\gamma}{L\,\omega_l}},
\end{equation}
where $m>0$ is the effective mass of the photon and $\gamma>0$ is the strength of the coupling.
In this case the assumptions above are satisfied, while $F_j\notin\ell^2(\Z)$. The results
below, however, only depend on these assumptions.

We control the system by varying the frequencies of the emitters in time: the frequency of the
$j$-th emitter is $\varepsilon_j+u_j(t)$, where $\varepsilon_j$ is its static value and $u_j$
is the control. As the static part is already included in $H$, this corresponds to the control
system
\begin{equation}\label{eq:ring}
 \ii\frac{\dd}{\dd t}\psi(t)=\Big(H+\sum_{j=1}^Nu_j(t)\proj{e_j}\Big)\psi(t).
\end{equation}
By Theorem~\ref{thm:criterion}, it is not restrictive to assume that the controls are arbitrarily
small, so that the frequencies of the emitters remain close to their static values, as required by
the rotating-wave approximation.

By condition~\ref{cond:i} of Theorem~\ref{thm:criterion}, the eigenvectors of $H$ which are
orthogonal to all of $e_1,\dots,e_N$, that is, those of the form $(0,\xi)$, are an obstruction
to approximate controllability. These are purely photonic states: no emitter is excited, and
the controls do not affect them. Their existence depends on whether the distances between the
emitters are commensurate with the length of the waveguide: as the modes $l$ and $-l$ have the
same frequency, they can be combined into a standing wave, which does not interact with the
emitters if all of them are at its nodes. As the nodes are at distance $L/(2l)$ from one
another, this happens for the integers $l$ in the set $\Lambda$ defined below. The following
theorem shows that these states are the only obstruction.

\begin{theorem}\label{thm:ring}
Let $\Lambda$ be the set of all integers $l\geq1$ such that
\begin{equation}\label{eq:commensurate}
 \frac{2l(x_j-x_k)}{L}\in\Z\qquad\text{for all }j,k=1,\dots,N,
\end{equation}
and let $\hil_0$ be the closed linear span of all the eigenvectors of $H$ of the form $(0,\xi)$.
\begin{enumerate}
 \item For every $l\in\Lambda$ there is, up to a factor, exactly one eigenvector
 $(0,\xi^{(l)})$ of $H$ with $\xi^{(l)}$ supported on $\{l,-l\}$, and the vectors
 $(0,\xi^{(l)})$, $l\in\Lambda$, are an orthogonal basis of $\hil_0$. All the propagators
 $U(T)$ of~\eqref{eq:ring} leave $\hil_0$ and $\hil_0^\perp$ invariant. They act on $\hil_0$ as
 $\ee^{-\ii T\omega}$, while their restrictions to $\hil_0^\perp$ are strongly dense in
 $\U(\hil_0^\perp)$.
 \item If at least one of the ratios $(x_j-x_k)/L$, $j,k=1,\dots,N$, is irrational, then
 $\Lambda$ is empty, $\hil_0=\{0\}$, and~\eqref{eq:ring} is approximately controllable. If all of them are rational, then~\eqref{eq:ring} is not approximately controllable; moreover,
$\Lambda$ is infinite, and $\hil_0$ is infinite-dimensional.
 \item Let at least one of the ratios $(x_j-x_k)/L$ be irrational. Then the frequency of
 one emitter, say the first, is sufficient to control the system: for all $\varepsilon_1\in\R$
 and almost every $(\varepsilon_2,\dots,\varepsilon_N)\in\R^{N-1}$, the
 system~\eqref{eq:ring} is approximately controllable with $u_2=\ldots=u_N=0$. If $N=2$, this
 holds for all but at most countably many $\varepsilon_2\in\R$.
\end{enumerate}
\end{theorem}
\begin{proof}
By Lemma~\ref{lem:hamiltonian}(b), $(0,\xi)$ is an eigenvector of $H$ with eigenvalue $E$ if
and only if $\xi\neq0$, $(\omega_l-E)\xi_l=0$ for all $l\in\Z$, and $\braket{F_j}{\xi}=0$ for
all $j$; note that the second condition implies $\omega\xi=E\xi\in\ell^2(\Z)$, and thus
$\xi\in\dom(\omega)$. By the second condition, for every $l\in\Z$ we have either $\omega_l=E$ or $\xi_l=0$. As
$\xi\neq0$, there is at least one $l$ such that $\omega_l=E$, and we can take $l\geq0$, since
$\omega_{-l}=\omega_l$. As the sequence $(\omega_l)_{l\geq0}$ is strictly increasing, no other
integer except $-l$ has this property. Hence $E=\omega_l$, and $\xi$ is supported on
$\{l,-l\}$. If $l=0$, the third condition gives $\overline{f_0}\,\xi_0=0$. As $f_0\neq0$ by assumption, this
implies $\xi_0=0$, and hence $\xi=0$, against the first condition: there is no solution. If $l\geq1$, the third condition reads
\begin{equation}
 \overline{f_l}\,\ee^{2\pi\ii lx_j/L}\,\xi_l+\overline{f_{-l}}\,\ee^{-2\pi\ii lx_j/L}\,\xi_{-l}=0,\qquad j=1,\dots,N,
\end{equation}
or equivalently, multiplying the $j$-th equation by $\ee^{2\pi\ii lx_j/L}$,
\begin{equation}
 \overline{f_l}\,\ee^{4\pi\ii lx_j/L}\,\xi_l=-\overline{f_{-l}}\,\xi_{-l},\qquad j=1,\dots,N.
\end{equation}
The right-hand side does not depend on $j$. Observe that $l\in\Lambda$ if and only if
$\ee^{4\pi\ii l(x_j-x_k)/L}=1$ for all $j,k$, that is, if and only if the phase
$\ee^{4\pi\ii lx_j/L}$ does not depend on $j$. If there is a nonzero solution, then $\xi_l$ and
$\xi_{-l}$ are both nonzero, since $f_{\pm l}\neq0$; therefore, the phase does not depend on
$j$, and $l\in\Lambda$. Conversely, if $l\in\Lambda$, the $N$ equations coincide, and they have
a nonzero solution, which is unique up to a factor. Solutions corresponding to different values
of $l$ have disjoint supports, and are thus orthogonal. This proves the first statement in (a). The operators $\proj{e_j}$ vanish on $\hil_0$, and $H$ is reduced by $\hil_0$, on which it acts as $\omega$; this gives the invariance of $\hil_0$ and $\hil_0^\perp$ and the action of the propagators on $\hil_0$.

We now apply Theorem~\ref{thm:criterion} to the restriction of $H$ to $\hil_0^\perp$, which has compact resolvent by Lemma~\ref{lem:hamiltonian}, and to the vectors $e_1,\dots,e_N\in\hil_0^\perp$. We first verify~\ref{cond:i}. Let $\phi\in\hil_0^\perp$ be an eigenvector of $H$ orthogonal to
all of $e_1,\dots,e_N$. Then $\phi$ is of the form $(0,\xi)$, and thus belongs to $\hil_0$ by
definition. Hence $\phi=0$, a contradiction, so~\ref{cond:i} holds. Suppose that~\ref{cond:ii} fails for a partition $I,I'$, and let $P$ be the orthogonal projection onto the closed linear span of $\{\ee^{-\ii tH}e_j:t\in\R,\ j\in I\}$. As this subspace is invariant under $\ee^{-\ii tH}$ for all $t\in\R$, $P$ commutes with
$\ee^{-\ii tH}$, and thus with $H$: if $\phi$ is in the domain of $H$, so is $P\phi$, and
$HP\phi=PH\phi$. Moreover, $Pe_j=e_j$ for $j\in I$, and $Pe_{j'}=0$ for $j'\in I'$, as
condition~\ref{cond:ii} fails. As $e_1,\dots,e_N$ are a basis of $\C^N$, the latter is invariant under $P$; since $P$ is
self-adjoint, so is its orthogonal complement. Therefore, $P(0,\xi)=(0,Q\xi)$ for all
$\xi\in\ell^2(\Z)$, where $Q$ is an orthogonal projection on $\ell^2(\Z)$. Let $\delta_0\in\ell^2(\Z)$ be the normalised vector supported on $l=0$, so that $\braket{F_j}{\delta_0}=\overline{f_0}$ for all $j$. By Lemma~\ref{lem:hamiltonian}(b), $H(0,\delta_0)=\big(\overline{f_0}\sum_{j=1}^Ne_j,\
\omega_0\delta_0\big)$. As $P$ commutes with $H$, we have
\begin{equation}
 H(0,Q\delta_0)=PH(0,\delta_0)=\Big(\overline{f_0}\sum_{j\in I}e_j,\ \omega_0\,Q\delta_0\Big).
\end{equation}
On the other hand, by the explicit expression~\eqref{eq:action} of $H$ applied to
$(0,Q\delta_0)$,
\begin{equation}
 H(0,Q\delta_0)=\Big(\sum_{j=1}^N\braket{F_j}{Q\delta_0}\,e_j,\ \omega\,Q\delta_0\Big).
\end{equation}
Comparing the second components, we find $\omega Q\delta_0=\omega_0Q\delta_0$, and hence
$Q\delta_0=c\,\delta_0$ for some $c\in\C$, since $\omega_l\neq\omega_0$ for $l\neq0$. Therefore,
$\braket{F_j}{Q\delta_0}=c\,\overline{f_0}$ for all $j$. Comparing the first components, we find
$c\,\overline{f_0}=\overline{f_0}$ for $j\in I$, and $c\,\overline{f_0}=0$ for $j\in I'$. As
$f_0\neq0$ and both $I$ and $I'$ are nonempty, this is a contradiction, and (a) is proved.

If one of the ratios is irrational, no $l\geq1$ satisfies~\eqref{eq:commensurate}; hence $\hil_0=\{0\}$, and (a) gives approximate controllability. If all the ratios are rational, \eqref{eq:commensurate} holds for some $l\geq1$, so that
$\hil_0\neq\{0\}$. Condition~\ref{cond:i} then fails, and~\eqref{eq:ring} is not approximately
controllable by Theorem~\ref{thm:criterion}. Moreover, \eqref{eq:commensurate} also holds
for all the multiples of $l$; hence $\Lambda$ is infinite, and $\hil_0$ is
infinite-dimensional. This proves (b).

To prove (c), let $H'$ be the operator $H$ with $\varepsilon_2=\ldots=\varepsilon_N=0$. By the argument above, which holds for all values of the frequencies, $H'$ satisfies conditions~\ref{cond:i} and~\ref{cond:ii} of Theorem~\ref{thm:criterion}. As $H=H'+\sum_{j=2}^N\varepsilon_j\proj{e_j}$, the claim follows from Proposition~\ref{prop:onecontrol}.
\end{proof}

Some comments are in order. The states in $\hil_0$ should not be confused with the dressed states
studied in~\cite{Lonigro2021ring,Ammara2025}, in which the emitters are excited with nonzero
amplitude. By Theorem~\ref{thm:ring}, a single emitter is never sufficient
to control the system, since for $N=1$ the set $\Lambda$ contains all $l\geq1$. Two emitters are
sufficient, provided that their distance is not commensurate with $L$; in this case, for almost
every value of the frequency of one of them, it is enough to vary the other. If instead $\hil_0$
is not trivial, the only states which cannot be controlled are those with a component in
$\hil_0$: by (a), every state in $\hil_0^\perp$ can be steered arbitrarily close to any other
state in $\hil_0^\perp$ with the same norm. This includes all the states in which one emitter
is excited and the field is in the vacuum.

If all the ratios $(x_j-x_k)/L$ are rational, then $\Lambda$ consists of all the multiples of
its smallest element $l_0$, which is large if some of these ratios have a large denominator in
lowest terms. In this case, only modes of high energy are decoupled from the emitters, and the
distinction between rational and irrational ratios is not relevant as long as only the modes
with $|l|<l_0$ are involved.

\begin{remark}\label{rem:parity}
In Theorem~\ref{thm:ring}, the frequencies of the emitters are controlled independently, or
only one of them is varied. If the controls are linked to each other, approximate
controllability may fail even if the distances are not commensurate with $L$. For instance,
consider two emitters with $\varepsilon_1=\varepsilon_2$ and the same control, $u_1=u_2$, and
let $f_{-l}=f_l$ for all $l\in\Z$. Then all the propagators commute with the unitary operator
which exchanges $e_1$ and $e_2$, and maps $(0,\xi)$ to $(0,\xi')$, with
$\xi_l'=\ee^{-2\pi\ii l(x_1+x_2)/L}\,\xi_{-l}$. Hence the system is not approximately
controllable. However, on each of the two
eigenspaces of this operator, corresponding to the eigenvalues $\pm1$, the control acts as a
rank-one projection, onto the vector $(e_1\pm e_2)/\sqrt2$. By Corollary~\ref{cor:cyclic}, one
finds that the restriction of the system to each of them is approximately controllable if
$(x_1-x_2)/L$ is irrational.
\end{remark}

\section{Limitations}\label{sec:limitations}

\subsection{Control time in the closed waveguide}

We apply Proposition~\ref{prop:time} to the model of Section~\ref{sec:ring}. The states orthogonal
to $e_1,\dots,e_N$ are those of the form $(0,\xi)$. By Lemma~\ref{lem:hamiltonian}(b), if
$\xi\in\dom(\omega)$, the two components of $(H-E)(0,\xi)$ are $(\braket{F_j}{\xi})_{j=1}^N$ and
$(\omega-E)\xi$. Therefore, for all $E\in\R$, all $T\geq0$ and all controls,
\begin{equation}\label{eq:photontime}
 \norm{U(T)(0,\xi)-\ee^{-\ii TE}(0,\xi)}
 \leq T\,\Big(\sum_{j=1}^N|\braket{F_j}{\xi}|^2+\norm{(\omega-E)\xi}^2\Big)^{1/2}.
\end{equation}
The controls can affect a photon only through its coupling with the emitters, which is itself not
controlled, and this takes a finite time.

In the closed waveguide, this gives a quantitative counterpart of Theorem~\ref{thm:ring}.
Let $f_{-l}=f_l$ for all $l\in\Z$. Given $l\geq1$, let $\xi\in\ell^2(\Z)$ be the vector supported
on $\{l,-l\}$ with $\xi_{\pm l}=\pm\ee^{\mp2\pi\ii lx_1/L}/\sqrt2$, that is, the normalised
standing wave with a node at $x_1$. Then $\omega\xi=\omega_l\xi$ and
$|\braket{F_j}{\xi}|=\sqrt2\,|f_l|\,|\sin(2\pi l(x_j-x_1)/L)|$, so that,
by~\eqref{eq:photontime} with $E=\omega_l$,
\begin{equation}\label{eq:almostcommensurate}
 \norm{U(T)(0,\xi)-\ee^{-\ii T\omega_l}(0,\xi)}
 \leq\sqrt2\,|f_l|\,T\,\Big(\sum_{j=1}^N\sin^2\frac{2\pi l(x_j-x_1)}{L}\Big)^{1/2}.
\end{equation}
If $l\in\Lambda$, all the emitters are at the nodes of the standing wave, and the right-hand side
vanishes. Hence $U(T)(0,\xi)=\ee^{-\ii T\omega_l}(0,\xi)$ for all $T\geq0$ and all controls: we
recover the fact that $(0,\xi)$ is not affected by the controls, which is the obstruction to
approximate controllability found in Theorem~\ref{thm:ring}. If $l\notin\Lambda$, the
right-hand side is not zero, but it is small if all the emitters are close to the nodes; in this
case, the standing wave can only be controlled in a long time. Indeed, if $(0,\xi)$ is steered to
a distance at most $\delta$ from a normalised state orthogonal to it, the right-hand side
of~\eqref{eq:almostcommensurate} is at least $\sqrt2-\delta$. Hence, while approximate controllability only depends on whether the ratios $(x_j-x_k)/L$ are
rational, the lower bound above depends continuously on the distance of the emitters from the nodes
of each mode: the closer they are, the longer the time needed. The commensurate case is the limit in which the latter becomes infinite.

\subsection{The infinite waveguide}

Theorem~\ref{thm:ring} holds for all lengths $L>0$, but it relies on $L$ being finite: only
in this case is the spectrum of $H$ discrete, as required by the recurrence argument of
Lemma~\ref{lem:recurrence}. In the formal limit $L\to\infty$, the waveguide becomes infinite, $H$
has a continuous spectrum, and photons can escape to infinity. It is not surprising that the
proof does not carry over, since most of the available criteria for approximate controllability
require a discrete spectrum, cf.~\cite{Chambrion2009,Boscain2012,Boscain2014}. This does not
exclude approximate controllability by itself: see~\cite{BeauchardPozzoli2025} for positive
results without this assumption. In this section we show that, in the infinite waveguide,
approximate controllability is indeed lost, even between single states.

For definiteness, we consider the model studied in~\cite{Facchi2019,Lonigro2021}. The emitters
are at distinct points $x_1,\dots,x_N\in\R$, $X=\R$ with the Lebesgue measure, and
\begin{equation}\label{eq:open}
 \omega(k)=\sqrt{k^2+m^2},\qquad F_j(k)=\sqrt{\frac{\gamma}{2\pi\omega(k)}}\,\ee^{-\ii kx_j},
\end{equation}
with $m,\gamma>0$, so that~\eqref{eq:formfactors} is satisfied. This is the continuous counterpart of~\eqref{eq:ringexample}, with the discrete wavenumbers
$2\pi l/L$ replaced by $k\in\R$, and the normalisation changed accordingly. We consider arbitrary controls acting on the emitters only: we take a locally integrable function $K$ on $[0,\infty)$ with values in the Hermitian $N\times N$ matrices, extended by zero to $L^2(\R)$, and denote by $U_K(t)$, $t\geq0$, the propagator generated by $H+K(t)$. Diagonal matrices correspond to controlling the frequencies of the emitters.

\begin{proposition}\label{prop:open}
Let $\omega$ and $F_1,\dots,F_N$ be as in~\eqref{eq:open}. For every normalised $\psi\in\hil$ and
every $\delta\in(0,1)$, there is a normalised vector $\chi\in\hil$ such that
\begin{equation}
 |\braket{\chi}{U_K(T)\psi}|\leq\delta
\end{equation}
for all $T\geq0$ and all $K$ as above. In particular, the set of all states reachable from $\psi$
is not dense in the unit sphere of $\hil$.
\end{proposition}

The proof is based on the following estimate, which holds in the general setting of
Lemma~\ref{lem:hamiltonian}. In contrast with Proposition~\ref{prop:time}, here the state is
compared with its evolution in the absence of emitters.

\begin{lemma}\label{lem:duhamel}
Let $\xi\in\dom(\omega)$. Then, for all $T\geq0$ and all $K$ as above, with $L^2(X,\mu)$ in place of
$L^2(\R)$,
\begin{equation}
 \norm{U_K(T)^*(0,\xi)-(0,\ee^{\ii T\omega}\xi)}
 \leq\int_0^T\Big(\sum_{j=1}^N|\braket{F_j}{\ee^{\ii t\omega}\xi}|^2\Big)^{1/2}\dd t.
\end{equation}
\end{lemma}
\begin{proof}
For $t\geq0$, let $c(t)\in\C^N$ be the vector with components
$\braket{F_j}{\ee^{\ii t\omega}\xi}$, $j=1,\dots,N$, so that the right-hand side is the integral
of $\norm{c(t)}$. The function $c$ is continuous because $\omega^{-1/2}F_j\in L^2(X,\mu)$ and
$\xi\in\dom(\omega^{1/2})$. For $t\in[0,T]$, let $\phi(t)=(0,\ee^{\ii(T-t)\omega}\xi)$. This is the evolution in the absence
of emitters which reaches $(0,\xi)$ at time $T$. Hence, the function
$t\mapsto U_K(t)^*\phi(t)$ takes the values $(0,\ee^{\ii T\omega}\xi)$ at $t=0$ and
$U_K(T)^*(0,\xi)$ at $t=T$, and we have to estimate the difference between them. To this end, we
compute its derivative. By
Lemma~\ref{lem:hamiltonian}(b), $\phi(t)$ is in the domain of $H$, and
\begin{equation}
 H\phi(t)=\ii\phi'(t)+(c(T-t),0).
\end{equation}
Moreover, $K(t)\phi(t)=0$, as $K(t)$ vanishes on the vectors of the form $(0,\xi)$. Since
$\frac{\dd}{\dd t}U_K(t)^*=\ii\,U_K(t)^*(H+K(t))$ on the domain of $H$, for almost every $t$ we
have
\begin{align}
 \frac{\dd}{\dd t}\,U_K(t)^*\phi(t)&=\ii\,U_K(t)^*\big(H+K(t)\big)\phi(t)+U_K(t)^*\phi'(t)\notag\\
 &=\ii\,U_K(t)^*\big(H\phi(t)-\ii\phi'(t)\big)\notag\\
 &=\ii\,U_K(t)^*(c(T-t),0),
\end{align}
and $t\mapsto U_K(t)^*\phi(t)$ is absolutely continuous. The claim follows by integrating on
$[0,T]$.
\end{proof}

\begin{proof}[Proof of Proposition~\ref{prop:open}]
Let $x_*=\max_jx_j$, let $g\in C_c^\infty((-\infty,0))$ be normalised in $L^2(\R)$, and, for
$y\geq x_*+1$, let $\xi_y(k)=g(k)\,\ee^{-\ii ky}$ and $\chi_y=(0,\xi_y)$. The vector $\chi_y$ is
normalised, as $|\xi_y(k)|=|g(k)|$ for all $k$. Moreover, $\xi_y\in\dom(\omega)$, since $\xi_y$
has compact support and $\omega$ is bounded on compact sets; we can thus apply
Lemma~\ref{lem:duhamel} to it. We prove that $\braket{\chi_y}{U_K(T)\psi}\to0$ as $y\to\infty$, uniformly in $T$ and $K$. We write
\begin{equation}
 \braket{\chi_y}{U_K(T)\psi}=\braket{(0,\ee^{\ii T\omega}\xi_y)}{\psi}
 +\braket{U_K(T)^*\chi_y-(0,\ee^{\ii T\omega}\xi_y)}{\psi}.
\end{equation}
Applying the Cauchy--Schwarz inequality and Lemma~\ref{lem:duhamel} to the second term, and
estimating the integral over $[0,T]$ with that over $[0,\infty)$, as the integrand is
nonnegative, we find
\begin{equation}\label{eq:twoterms}
 |\braket{\chi_y}{U_K(T)\psi}|
 \leq|\braket{(0,\ee^{\ii T\omega}\xi_y)}{\psi}|+\norm{\psi}\int_0^\infty\norm{c_y(t)}\,\dd t,
\end{equation}
where $c_y(t)\in\C^N$ is the vector with components
\begin{equation}
 \braket{F_j}{\ee^{\ii t\omega}\xi_y}=\int_\R\sqrt{\frac{\gamma}{2\pi\omega(k)}}\,g(k)\,\ee^{\ii(t\omega(k)-k(y-x_j))}\,\dd k .
\end{equation}
The derivative $\omega'(k)=k/\sqrt{k^2+m^2}$ is increasing, and negative for $k<0$. Since the
support of $g$ is a compact subset of $(-\infty,0)$, its largest element $k_0$ is negative, and
$\omega'(k)\leq\omega'(k_0)=-v$ for all $k\in\supp g$, with $v=|k_0|/\sqrt{k_0^2+m^2}>0$. For $t\geq0$, the derivative of the phase $\theta(k)=t\omega(k)-k(y-x_j)$ thus satisfies
\begin{equation}
 |\theta'(k)|\geq y-x_*+vt,\qquad k\in\supp g,
\end{equation}
while $|\theta''(k)|+|\theta'''(k)|\leq Ct\leq(C/v)\,|\theta'(k)|$ on $\supp g$, with $C$ independent of $t$ and $y$. Integrating by parts twice, we find $\norm{c_y(t)}\leq C'(y-x_*+vt)^{-2}$, with $C'$ independent of $t$ and $y$. The second term in~\eqref{eq:twoterms} is therefore bounded by $\norm{\psi}\,C'/(v(y-x_*))$.

Let $\eta\in L^2(\R)$ be the second component of $\psi$. The first term in~\eqref{eq:twoterms} is the modulus of
\begin{equation}
 \int_\R\overline{g(k)}\,\eta(k)\,\ee^{\ii(ky-T\omega(k))}\,\dd k .
\end{equation}
We cannot integrate by parts directly, since $\eta$ is not differentiable in general. However,
$\overline{g}\,\eta\in L^1(\R)$ is supported in a compact subset of $(-\infty,0)$; hence, for
every $\kappa>0$, there is $r\in C_c^\infty((-\infty,0))$ with
$\norm{\overline{g}\,\eta-r}_{L^1}\leq\kappa$. As the exponential has unit modulus, replacing
$\overline{g}\,\eta$ with $r$ changes the integral by at most $\kappa$, for all $y$ and $T$.
Let $w>0$ be such that $\omega'(k)\leq-w$ on $\supp r$. The phase $ky-T\omega(k)$ has derivative at least $y+wT$ on $\supp r$, and second derivative bounded by $C''T$. One integration by parts gives
\begin{equation}
 \Big|\int_\R r(k)\,\ee^{\ii(ky-T\omega(k))}\,\dd k\Big|\leq\frac{\norm{r'}_{L^1}}{y+wT}+\frac{C''T\,\norm{r}_{L^1}}{(y+wT)^2},
\end{equation}
and, since $T/(y+wT)\leq1/w$, the right-hand side vanishes as $y\to\infty$, uniformly in $T\geq0$. As $\kappa$ is arbitrary, so does the first term in~\eqref{eq:twoterms}. The first statement follows by taking $\chi=\chi_y$ with $y$ large enough.

To prove the second,
suppose that the set of all states reachable from $\psi$ is dense in the unit sphere. Then there are
$T$ and $K$ such that $U_K(T)\psi$ is arbitrarily close to $\chi$, so that
$|\braket{\chi}{U_K(T)\psi}|$ is arbitrarily close to $1$. As $\delta<1$, this contradicts the first
statement.
\end{proof}

As $\delta$ is arbitrary, Proposition~\ref{prop:open} shows that there are states which are almost
orthogonal to all the states reachable from $\psi$. The states $\chi_y$ used in the proof, with $y$
large, have this property, and have a clear physical meaning: $\chi_y$ is a photon localised around
the point $y$, to the right of all the emitters, and moving to the left, i.e.\ towards them. Going
backwards in time, such a photon only gets farther away from the emitters: it has never
interacted with them, and thus cannot have been produced by acting on them. If it is far enough,
it is not present in the initial state $\psi$ either, up to a small error. In other words, in the
infinite waveguide one can emit photons, but one cannot prepare incoming ones. In the closed
waveguide, instead, a photon which is emitted on one side of the emitters eventually approaches
them from the other side, and this obstruction does not arise; however, this takes a time of the
order of $L$, which diverges in the limit of an infinite waveguide. This argument does not concern the bound states in the
continuum~\cite{Facchi2019,Lonigro2021}, in which the field is confined among the emitters:
whether they can be controlled is an open question.

\section{Concluding remarks}\label{sec:conclusions}

For a drift with compact resolvent and controls given by rank-one projections, we have shown that
approximate controllability is equivalent to two conditions which do not involve the spectral
gaps of the drift, and that a single control is then sufficient, for almost every choice of the
static amplitudes of the others. For $N$ emitters in a closed waveguide, this means that the
system can be controlled by varying the frequencies of the emitters if and only if their
distances are not all commensurate with the length of the waveguide; this is not possible in
arbitrarily small time, nor in an infinite waveguide.

A natural extension concerns \emph{singular} rank-one perturbations, formally given by
$u(t)\proj{e}$ with $e\notin\hil$, and defined through their quadratic form. General criteria for
form perturbations are given in~\cite{Balmaseda2025}, by extending those
of~\cite{Chambrion2009,Boscain2012}. Like the latter, they require some transitions of the drift
to be non-resonant, which in the presence of resonances has to be achieved by first perturbing
the drift. The strategy of this paper could avoid this step, at the price of being restricted to
a smaller class of controls. The extension is not immediate, since the unitary group generated by $\proj{e}$ alone, on which our
proof relies, is not defined if $e\notin\hil$. It would apply, for instance, to the boundary control
of one-dimensional systems, as varying the parameter of a Robin boundary condition is a singular
rank-one perturbation. It would also be a first step towards controlling the waveguide through the
form factors $F_j$, instead of the frequencies of the emitters; in this case the perturbation has
rank two, and is singular whenever $F_j\notin L^2(X,\mu)$.

In contrast, the lower bound on the control time in Proposition~\ref{prop:time} extends directly to
all these cases. Its proof only relies on the weak form of the Schr\"odinger equation, which also
holds for form perturbations, cf.~\cite{Balmaseda2024}, and on the existence of states in the domain
of $H$ on which the perturbation vanishes, such as those with $\braket{e}{\phi}=0$ for the
perturbation $u(t)\proj{e}$. Approximate controllability in arbitrarily small time is thus excluded
for singular perturbations of finite rank as well, whenever the dynamics is well defined.

Finally, our results on the waveguide are limited to the sector with one excitation. With more excitations, the controls no
longer have finite rank, and are not even compact; a different approach is then needed.

\subsection*{Data Availability}
No datasets were generated or analysed during the current study.
\subsection*{Competing interests}
The author has no competing interests to declare that are relevant to the content of this article.

\printbibliography

\end{document}